\documentclass[11pt,letterpaper]{article}
\usepackage[T1]{fontenc}
\usepackage{lmodern}
\usepackage[margin=1in,includeheadfoot]{geometry}
\usepackage{amsmath,amssymb}
\usepackage{textcomp}
\usepackage{graphicx}
\usepackage{microtype}
\usepackage{caption}
\usepackage[numbers,sort&compress]{natbib}
\usepackage{xurl}
\usepackage[hidelinks]{hyperref}

\usepackage[english]{babel}
\usepackage{booktabs}
\usepackage{multirow}
\usepackage{adjustbox}
\usepackage{seqsplit}
\usepackage{tikz}
\usetikzlibrary{arrows.meta,fit,positioning,shapes.geometric}
\newcommand{\tablescale}{1}
\newcommand{\arxivtable}[1]{\adjustbox{max width=\linewidth}{\scalebox{\tablescale}{#1}}}
\title{Building a Contract-Guided Agent for Big Data at ByteDance:
Evidence, Plans, and Verified Outcomes}

\date{}

\newcommand{\AuthorEntry}[3]{%
  \begin{tabular}[t]{c}
    \normalsize #1\\
    \small ByteDance\\
    \small #2, China\\
    \small #3
  \end{tabular}%
}
\author{%
  \begin{tabular}{ccc}
    \AuthorEntry{Bin Liu\thanks{Corresponding authors: Bin Liu, Yilei Wang, and Yifeng Lu.}}{Hangzhou}{liubin.007@bytedance.com} &
    \AuthorEntry{Yilei Wang\textsuperscript{*}}{Hangzhou}{wangyilei.wyl@bytedance.com} &
    \AuthorEntry{Yifeng Lu\textsuperscript{*}}{Beijing}{yifeng.lu@bytedance.com}\\[1em]
    \AuthorEntry{Yingchao Li}{Hangzhou}{liyingchao.lyc@bytedance.com} &
    \AuthorEntry{Xiaoyu Li}{Beijing}{lixiaoyu.2sre@bytedance.com} &
    \AuthorEntry{Yuanpu Ding}{Hangzhou}{dingyuanpu@bytedance.com}\\[1em]
    \multicolumn{3}{c}{\AuthorEntry{Jun Guo}{Shanghai}{guojun.jason@bytedance.com}}
  \end{tabular}%
}

\hypersetup{
  pdftitle={Building a Contract-Guided Agent for Big Data at ByteDance: Evidence, Plans, and Verified Outcomes},
  pdfauthor={Bin Liu, Yilei Wang, Yifeng Lu, Yingchao Li, Xiaoyu Li, Yuanpu Ding, Jun Guo},
  pdfkeywords={Big data, domain-specialized agents, operations, data analysis, data engineering, evidence contracts, data-task compilation}
}

\begin{document}
\maketitle

\begin{abstract}
Big-data agents must distinguish a plausible diagnosis from a supported cause,
and a successful tool call from a completed task. We present a
domain-specialized agent deployed at ByteDance that makes these distinctions
through evidence, plan, and outcome contracts instantiated from versioned
domain knowledge. To ground these checks, engine-aware adapters retain bounded
observations and access to their sources. Condition-linked feedback routes
missing evidence to acquisition and defective claims or plans to bounded
revision. Scoped human decisions authorize effects or adjudicate
policy-eligible unresolved checks, while outcome predicates alone determine
closure. Within the same lifecycle, the agent expresses plans generated by a
large language model in \emph{Pacta}, a domain-specific language whose compiler
deterministically lowers them to
SQL under typed schemas and trusted metric, dimension, and grain declarations.
Bounded catalog views constrain generation, while compiler-side dependency
closure preserves the declarations needed for lowering.

Production evaluation connects evidence-grounded diagnosis to verified recovery:
in a random 500-case cohort, post-hoc context supplementation raises diagnosis
acceptance from 84.6\% to 98.4\%, and follow-up confirms recovery in
462 of 492 outcome-evaluable runs. Controlled replays show fewer false
completions with localized feedback and outcome checks, while
engine-aware reduction and source retrieval improve cause-and-action judgments.
On 2,147 Spider questions, Pacta achieves 88.03\% execution accuracy without
task-specific training, exceeding the evaluated text-to-SQL baselines.
Compiler probes connect declaration violations to concrete result failures.
Complete-agent comparisons further show higher operational outcome-pass rates
and simulated data-task accuracy than a general-purpose agent on shared suites.
\end{abstract}

\noindent\textbf{Subject areas:} Database management system engines; intelligent agents.


\section{Introduction}
\label{sec:introduction}

Big-data agents investigate failures spanning compute, storage, scheduling,
and service state, and interpret queries against schemas and registered metrics.
Tool access alone specifies neither sufficient evidence, admissible plans,
nor completion. Industrial RCA systems use tool-augmented
investigation~\cite{wang2024rcagent}, structure operational experience for
diagnosis~\cite{zhou2026dbaiops}, and learn tool-use policies from interaction
outcomes~\cite{chen2026dbagent}.
Our focus is connecting these boundaries through engine-specific artifacts:
failed Spark stages, Ray runtime artifacts, storage observations, and OLAP
profiles. An OOM message alone does not establish data skew as the cause, an
accepted submission does not establish job success, and an executable SQL join can
inflate a registered metric. Each failure requires a different check but the same
discipline: retain the dependency between the observation, proposed plan,
and predicate used to close the task.

We present a domain-specialized agent for big-data
platforms.\footnote{Its deployed operational capabilities are productized and
offered to customers as EMR Agent, an integrated capability of the EMR product
from Volcano Engine, ByteDance's cloud service platform.} Operational tasks
diagnose and manage jobs, clusters, and services across Spark, Ray, Presto,
Doris, StarRocks, and Hadoop. Data tasks construct executable queries for
analysis and represent engineering workflows as typed plans. We evaluate the
shared lifecycle through production diagnosis and recovery records, controlled
contract studies, and public or simulated query workloads exercised through
the production service.

At admission, versioned procedural guidance and catalog declarations bind to
the task's scope and instantiate three boundaries: \emph{evidence contracts} specify
observations and context, \emph{plan contracts} constrain recommendations and
actions or declarative data-task programs, and \emph{outcome contracts} define
acceptance predicates.
The shared runtime binds observations, plans, and human decisions to the task
identity and dependency versions. Missing evidence remains unresolved;
condition-linked feedback guides bounded acquisition and revision. Across
workloads, declared write effects require authorization over approved targets
and arguments followed by reconciliation; unresolved judgments may enter
policy-scoped human adjudication. Both decisions permit an attempt, while
applicable outcome predicates determine closure. Follow-up verifies operational
recovery, and query closure requires correct results with the requested
coverage. The shared abstraction organizes these dependencies, check states,
and failure routes while retaining task-specific acceptance criteria.

This paper makes three contributions.
\paragraph{A lifecycle with explicit verification boundaries.}
We describe how the agent lifecycle binds versioned domain knowledge,
engine-specific evidence, proposed plans, and task outcomes, including
unresolved states and resumable human decisions
(Section~\ref{sec:execution-loop}). The reusable contribution is the dependency
between these checks: new evidence changes what may be claimed, changed
arguments or dependency snapshots invalidate decisions, and execution alone
cannot close a task.
\paragraph{Evidence-grounded correction and verified closure.}
We turn contract-check failures into actionable feedback that identifies the
affected claim or plan and routes missing evidence to acquisition or defects
to bounded revision (Section~\ref{subsec:feedback-revision}). Engine-aware
reduction and source retrieval preserve access to the observations needed for
these checks within bounded context. Rechecking revised artifacts and requiring
outcome predicates for closure connects diagnosis, correction, and verified
recovery. A 500-case production audit with follow-up and controlled replay
studies evaluate diagnosis quality, repairability, and reductions in false
completion (Section~\ref{subsec:production-results}).
\paragraph{A declarative plan language for data tasks.}
We introduce \emph{Pacta}, a DSL for expressing data-task plans under the same
contract boundaries (Section~\ref{sec:pacta-component}). Bounded catalog views
restrict generation to exposed objects, while compiler-side dependency closure
retains the declarations required for deterministic SQL lowering. The model
selects the computation; the compiler enforces applicable field, metric,
dimension, and grain constraints under trusted declarations. Bounded plan
review supports revision, and result predicates determine query closure;
typed workflows provide a separate DAG compilation target. Full-split
benchmarks show higher execution accuracy without task-specific training than
evaluated pipelines spanning prompt decomposition, lightweight fine-tuning,
and multi-candidate generation. Component studies and executable probes
examine dependency closure, plan review, declaration enforcement, and result
coverage alongside model-resource tradeoffs
(Section~\ref{subsec:component-results}).

Shared-workload comparisons with Doubao Work further demonstrate the
integration's end-to-end value: higher operational outcome-pass and simulated
data-task correctness rates, with the strongest operational separation in
safeguard handling (Section~\ref{subsec:agent-comparison-results}). These
comparisons assess complete configured agents under task-specific outcome
criteria.

\section{Workloads and Requirements}
\label{subsec:emr-system}

\subsection{Workload Scope and Evidence}

Our system supports operational and data tasks within the same lifecycle.
\emph{Operational tasks} cover Spark, Ray, Presto, Doris, StarRocks, and Hadoop,
using logs, metrics, configuration, events, and service state for diagnosis
and platform management. \emph{Data tasks} use requests,
schemas, metric definitions, relationships, and execution constraints to
construct queries or workflows. Engineering spans both task families.
Effects are independent of task family: reads acquire observations, while
declared writes modify external state. Operational calls carry registered
read and write labels checked at dispatch; a Pacta \texttt{WRITE} declaration
marks a data plan as state changing. Writes expose targets and arguments for
authorization and subsequent reconciliation.

\subsection{Verification Requirements}

Consider a typical Spark OOM investigation. A \texttt{Java heap space} error
and a large sort-spill event establish symptoms,
but do not by themselves show that oversized partitions caused the failure.

\paragraph{R1: Evidence under bounded context.}
Testing the OOM hypothesis requires partition statistics, spill observations,
data distributions, and memory settings for the failed run and time window.
Engine-specific reduction must retain anomalies and access to original logs
and profiles. Data tasks similarly require schemas, metric definitions, and
relationships. Missing context, failed acquisition, and negative observations
must remain distinct.

\paragraph{R2: Plan checks must precede applicable execution.}
A partition-count change requires evidence of oversized partitions and
authorization over the target run and configuration diff. Recommendations
require applicability conditions; Pacta programs must satisfy constraints on
name scope, metric definitions, dimension exposure, cardinality, and type.
Workflow declarations expose budget and write-key requirements for static
policy checks and runtime enforcement.
Intent correctness remains a separate outcome requirement.

\paragraph{R3: Outcome checks govern closure; feedback guides revision.}
The new run's terminal state, requested output, and memory observations
determine whether remediation succeeded. Missing outcome evidence leaves the
task unresolved. Online diagnosis uses customer follow-up, while benchmark
queries use executable references. Failures guide revision, and each revised
artifact is rechecked with its bound dependencies; a successful call or
candidate self-assessment alone cannot close a task.

\section{Contract-Guided Lifecycle}
\label{sec:execution-loop}

\subsection{Lifecycle Overview}

\begin{figure}
  \centering
  \resizebox{\textwidth}{!}{%
  \begin{tikzpicture}[
    component/.style={draw,rounded corners=1pt,align=center,font=\scriptsize,
      minimum height=10mm},
    contract/.style={component,text width=42mm,fill=blue!8},
    mechanism/.style={component,text width=42mm,fill=gray!8},
    flow/.style={-{Latex[length=2mm]},thick},
    feedback/.style={-{Latex[length=2mm]},thick,dashed}]

    \node[component,text width=28mm] (request) at (0,1.6)
      {Request\\goal, target, time, effect};
    \node[component,text width=42mm,fill=green!8] (knowledge) at (0,-1.8)
      {Versioned Domain Knowledge\\procedures, rules, schemas, metrics};
    \node[component,text width=38mm] (envelope) at (4.3,-0.1)
      {Task Envelope\\identity, scope, bound versions};

    \node[contract] (evidence) at (8.3,1.1)
      {Evidence Contract\\required context, source, coverage};
    \node[contract] (plan) at (13.0,1.1)
      {Plan Contract\\claim or action constraints};
    \node[contract] (outcome) at (17.7,1.1)
      {Outcome Contract\\acceptance and closure predicates};

    \node[mechanism] (evidence-mech) at (8.3,-1.0)
      {Evidence realization\\adapters, source views, catalog resolver};
    \node[mechanism] (plan-mech) at (13.0,-1.0)
      {Plan realization\\claim checks, authorization, Pacta compiler};
    \node[mechanism] (outcome-mech) at (17.7,-1.0)
      {Outcome realization\\state reads, follow-up, executor, scorer};

    \node[component,text width=58mm,fill=orange!10] (runtime) at (13.0,-3.1)
      {Shared Contract Runtime\\check condition state; acquire, revise,\\request review, execute, or stop};
    \node[component,text width=28mm] (terminal) at (18.9,-3.1)
      {Terminal State\\accepted, failed,\\or unresolved};

    \draw[flow] (request) -- (envelope);
    \draw[flow] (knowledge) -- (envelope);
    \draw[flow] (envelope.north) -- (4.3,2.1) -| (evidence.north);
    \draw[flow] (envelope.north) -- (4.3,2.1) -| (plan.north);
    \draw[flow] (envelope.north) -- (4.3,2.1) -| (outcome.north);
    \draw[flow] (evidence) -- (evidence-mech);
    \draw[flow] (plan) -- (plan-mech);
    \draw[flow] (outcome) -- (outcome-mech);
    \draw[flow] (evidence-mech) -- (runtime);
    \draw[flow] (plan-mech) -- (runtime);
    \draw[flow] (outcome-mech) -- (runtime);
    \draw[flow] (runtime) -- (terminal);
    \draw[feedback] (runtime.west) to[bend left=18] (envelope.south);
  \end{tikzpicture}
  }
  \caption{System overview. A request and versioned domain knowledge form a
  task envelope that instantiates evidence, plan, and outcome contracts.
  The shared runtime evaluates their condition states and routes failures;
  domain-specific mechanisms acquire evidence, validate or execute plans, and
  verify outcomes. Dashed flow denotes bounded feedback and retry.}
  \label{fig:system-overview}
\end{figure}
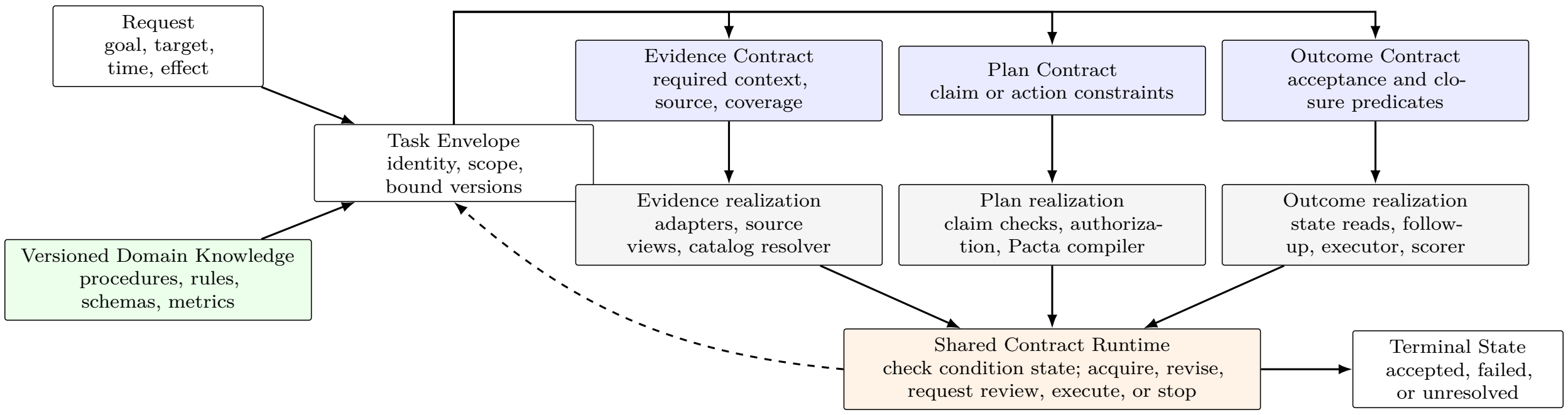

Every admitted task has a versioned \emph{task envelope} containing its goal,
target and time scope, knowledge snapshot, evidence requirements, proposed
effects, and outcome predicates (Figure~\ref{fig:system-overview}).
The runtime binds knowledge, observations, proposals, and decisions to task
identity and applicable target, time, and dependency versions.
Run IDs link requests, calls, evidence, approvals, and outcomes so that each
task's observations, decisions, and outcome checks can be reviewed together.
Exports use stable aliases to preserve these associations while omitting
sensitive payloads.
Bound knowledge instantiates evidence, plan, and outcome contracts, realized
by adapters, validators, compilers, executors, and scorers. Evidence resolution
and plan checks precede applicable execution and outcome evaluation.
Missing evidence routes to bounded acquisition; unsupported claims or invalid
plans to bounded revision.
Required authorization or policy-eligible unresolved conditions suspend
execution for scoped human review; exhausted tasks stop or enter review
according to policy.

\subsection{Domain Knowledge and Task Binding}
\label{subsec:knowledge-binding}

We define \emph{domain knowledge} as reusable, versioned artifacts that encode
workload interpretation and task requirements. It includes procedural guidance
for task routing, evidence acquisition, applicable operations, and safety
boundaries, as well as declarative artifacts that encode schemas, metrics,
relationships, and execution constraints. Catalog declarations provide typed
inputs that resolvers and compilers can enforce, and a task may bind both forms.

At admission, the runtime binds the selected knowledge artifacts and their
versions to the task envelope. This binding instantiates evidence requirements,
plan constraints, and outcome predicates, and records the applicable versions
on dependent artifacts. For operational tasks, adapters use the bound guidance
to collect versioned telemetry observations. For data tasks, the catalog resolver
selects, closes, and versions the applicable portion of the authoritative
catalog. The resulting observations and catalog snapshot supply evidence. A
changed knowledge binding requires the runtime to resolve dependent evidence
again and revalidate candidate plans and human decisions.

\subsection{Contract Boundaries}
\label{subsec:contract-boundaries}

Our system defines three contract boundaries: evidence, plan, and outcome.
Contracts at these boundaries bind goals, target and artifact versions,
required context, proposals, and acceptance predicates
(Table~\ref{tab:contract-realizations}). Evidence records source, event time,
version, location, and coverage; source resolution checks association with the
target and time scope. Partial acquisition and empty results do not establish absence of
an anomaly or completeness of an inventory.
Data-task plan contracts are expressed as Pacta programs;
Section~\ref{sec:pacta-component} details their query language and compilation.

\begin{table}
  \centering\small
  \caption{Concrete contract representations and checks. Each realization
  encodes the boundaries in its workload artifacts.}
  \label{tab:contract-realizations}
  \arxivtable{%
  \begin{tabular}{@{}p{17mm}p{65mm}p{65mm}@{}}
    \toprule
    Boundary & Diagnosis and operations & Analysis and engineering \\
    \midrule
    Evidence &
    Request target and window, source locator, observation and coverage
    $\rightarrow$ source resolution and claim-support checks
    $\rightarrow$ supporting evidence or a decision to acquire more evidence or request review. &
    Catalog entries with physical schemas and optional semantic declarations
    $\rightarrow$ catalog resolution
    $\rightarrow$ bounded generation context or unresolved declarations. \\
    Plan &
    Tool name, arguments, registered effect, and authorization context
    $\rightarrow$ dispatch and permission checks
    $\rightarrow$ executable call, revision, or pending authorization or review. &
    Pacta program and applicable declarations
    $\rightarrow$ parser, validator, and compiler
    $\rightarrow$ parameterized SQL, typed DAG, localized feedback, or
    pending review. \\
    Outcome &
    Claims, customer follow-up, resource or job state, and requested output
    $\rightarrow$ resolution review or reconciliation of state or output
    $\rightarrow$ accepted, failed, or unresolved task. &
    Query evaluation: bound SQL, execution status, result shape, and
    reference or business predicate
    $\rightarrow$ executor and result scorer
    $\rightarrow$ accept, stage-qualified feedback, or stop. \\
    \bottomrule
  \end{tabular}
  }
\end{table}

\paragraph{Condition states and guarantees.}
Across workload realizations, each registered condition is marked
\texttt{satisfied}, \texttt{violated}, \texttt{unresolved}, or
\texttt{not\_applicable}; the candidate itself cannot waive a required
condition. Source identity, argument hashes, and declared types admit
deterministic checks, whereas causal support requires domain judgment and
customer resolution requires follow-up. Thus, missing partition statistics
leave a skew claim unresolved rather than proving it false, and write approval,
report release, and task completion remain separate events. For queries,
orchestration retains the declaration snapshot, metric grain, compiled artifact,
and executed result bound to the task.

\paragraph{Human decision requests.}
When a registered effect requires authorization or a policy-eligible condition
remains unresolved after bounded acquisition or revision, the runtime suspends
the task and records a version-bound human-decision request. The request binds
the task, contract boundary, affected condition, candidate artifact, and
evidence or catalog snapshot. Section~\ref{subsec:action-control} details effect
authorization, predicate adjudication, resumption, and outcome verification.

\paragraph{Closure conditions.}
Supported causes and applicable recommendations permit report release;
resolution additionally requires follow-up. Inventory closure requires
reconciliation against an authoritative accessible list. A job-submission task
closes only when the run reaches terminal success and its output satisfies the request.
A task may be closed only when every applicable outcome predicate is
\texttt{satisfied}. An observed violation fails verification, whereas an
unresolved predicate prevents closure.

\subsection{Evidence Acquisition}
\label{subsec:evidence-acquisition}

\paragraph{Adapter interface.}
For operational tasks, our system implements the evidence boundary
through domain-specific evidence adapters. Each adapter is associated with an
engine and deployment context; diagnostic policy and causal judgment remain
outside its scope. Given a task identity, target, time window, and set of
evidence requirements, the adapter maps each requirement to logical source
operations, binds their source-specific inputs, and applies normalization and
reduction rules. It also retains locators for recovering source records. The
adapter returns a versioned evidence bundle whose items identify the source,
target and event-time coverage, acquisition status, normalized observation,
and source handle. This interface lets the shared runtime reason about
dependencies without imposing one telemetry schema on Spark stages, Ray
actors, or OLAP query profiles. For data tasks, the catalog resolver performs
the corresponding evidence realization
over schemas, metrics, dimension exposure, and relationships.

\paragraph{Acquisition states.}
Acquisition status is recorded per source rather than collapsed into a single
availability flag. \texttt{available} means the requested scope was observed,
\texttt{empty} means a successfully queried and sufficiently covered source
returned no matching records, \texttt{partial} records limited or incomplete
coverage, and \texttt{failed} records an acquisition failure. These states
describe collection, not claim support: an available OOM message may satisfy a
symptom requirement while leaving a skew-causality requirement unresolved.
Likewise, a partial window with no matching records cannot establish that an
anomaly was absent. For data tasks, the same states describe catalog
resolution: \texttt{available} records a resolved and versioned catalog scope,
\texttt{empty} a successful lookup with no matching declaration,
\texttt{partial} an incompletely closed dependency set, and \texttt{failed} an
unsuccessful catalog lookup or snapshot operation. An empty or partial catalog
result leaves the corresponding grounding requirement unresolved and does not
permit undeclared schema, metric, or relationship references.

\subsection{Evidence Reduction}
\label{subsec:evidence-views}

Evidence acquisition can produce logs, profiles, time series, and
catalog snapshots that exceed the agent's context budget. Even when they fit,
long inputs can impair reliable use of relevant evidence, particularly when it
appears in the middle of the context~\cite{liu2024lost}. Simply truncating or
uniformly summarizing these artifacts can instead remove sparse anomalies,
cross-object dependencies, or provenance needed for claim verification. Our
system therefore applies structure-aware reduction to free-form text, numeric
series, structured runtime objects, and catalog snapshots.

\paragraph{Free-form evidence.}
Free-form text uses query-aware passage selection followed by constrained lossy
compression. Selective Context prunes lexical units with low LM-estimated
self-information, whereas LongLLMLingua uses question-conditioned
coarse-to-fine scoring and budget allocation to retain query-relevant
content~\cite{li2023selectivecontext,jiang2024longllmlingua}. Our reducer adapts
this selective-compression principle to verifiable evidence: event boundaries,
source identity, timestamps, exception neighborhoods, and terms relevant to
the evidence requirements are retained, while repeated templates and
low-information spans are summarized. LLM summaries are recorded as derived
views: each summary sentence carries source locators, and contract satisfaction
is determined from the source-located passages.

\paragraph{Time series.}
Numeric series use anomaly-preserving temporal aggregation. The available
context budget and time span determine an initial bucket width.
Boundary and extremum retention is inspired by M4's selection of first,
last, minimum, and maximum samples within time buckets~\cite{jugel2014m4}.
Our reducer records boundary values, extrema, count, and mean in each bucket. Adjacent
buckets are then merged when their combined maximum-to-minimum ratio falls
within a configured threshold (empirically set to 15\% in our production
deployment). This criterion
compresses the piecewise-stable and slowly varying telemetry common in
diagnostic workloads, while explicit retention of alerts, change points, and
threshold crossings preserves sparse diagnostic events. Aggregates retain
handles to original samples for verification of transient spikes.

\paragraph{Structured artifacts and catalogs.}
Structured runtime evidence and catalog snapshots use dependency-preserving
projection. Spark views retain failed or slow stages, representative tasks,
ordered exception neighborhoods, and Driver and Executor roles. OLAP and cluster
views retain high-cost operators, role distributions, and abnormal components.
For data tasks, the reducer projects a bounded model-facing slice from the
authoritative catalog under the scope rules in
Section~\ref{sec:pacta-component}.

Seed linking operates only over these model-facing objects and adapts a CHESS
retrieve-then-prune configuration~\cite{talaei2024chess}: request keywords retrieve
matching values through locality-sensitive hashing and catalog descriptions
through vector search; column filtering, table selection, and a final column
pass construct a bounded catalog slice for generation. We apply the same
stages to physical fields, registered metrics, and exposed dimensions as
applicable. CHESS retains primary and foreign key columns during schema
selection. Our compiler-side worklist closes the selected set to a fixed
point by adding owning entities, metric grain, fixed filters, and the
relationship paths, join keys, and cardinalities needed for lowering.
Dependency inclusion does not add an object to the model-facing slice or make
it a legal direct reference in the Pacta program.
AutoLink uses LLM-guided schema exploration and expansion to construct the
schema supplied to SQL generation~\cite{wang2026autolink}. Our reducer uses
ranked retrieval retries and deterministic dependency closure under catalog
scope rules. If no candidate exceeds the configured linking threshold or closure
cannot connect a required element, the reducer retrieves the next-ranked batch
and repeats closure. Expansion stops when all request terms are
grounded, the view budget is exhausted, or an iteration adds no declaration;
remaining references are marked unresolved. The full catalog, including
physical schemas and optional semantic declarations, remains authoritative
for compilation.

\paragraph{Bounded outputs and source recovery.}
These reductions share one output contract: a bounded view records its method,
budget, coverage, omitted groups, artifact version, and source handles. As with
RCAgent snapshot keys~\cite{wang2024rcagent}, full results remain outside context
behind those handles. Range reads, contextual pattern search, and JSON
selection, filtering, sorting, and pagination recover omitted details; for example,
selecting one stage's five longest tasks. Retrieval failures mark the
corresponding evidence unresolved, and recorded coverage defines the scope of
each bounded view.

\subsection{Pacta Plans}
\label{sec:pacta-component}

Within the shared lifecycle, we introduce \textit{Pacta}, a DSL for representing
data-task plans. It provides one structured query language over catalog entries
with optional semantic declarations, plus a separate typed-workflow plan family.

Given a request and the bounded model-facing catalog slice from
Section~\ref{subsec:evidence-views}, the LLM emits a Pacta program.
The Pacta parser and validator construct and check its abstract syntax tree; the
compiler then produces SQL or a typed workflow DAG. For structured queries, SQL
construction, parameter extraction, and dialect rendering are deterministic
and invoke no LLM. The shared runtime executes the compiled artifact and
evaluates the applicable outcome predicates.

\paragraph{Query construction.}
Each generation attempt renders the request and model-facing catalog slice
into a prompt and uses one model call to produce a Pacta program; bounded
feedback permits further attempts. Typed relational and analytical operators
replace expanded SQL clauses and dialect syntax. The language composes query
blocks, joins, scalar and aggregate expressions, named subplans, set
operations, and windowed computations. Optional semantic declarations fix
metric predicates, dimension exposure, and admissible relationships for the
tables to which they apply.
The model selects the computation; the Pacta compiler constructs the executable
plan. End-to-end comparisons measure this combined data-task path, while
deterministic probes examine Pacta compiler checks. Intent correctness is
assessed separately through the applicable outcome predicates.

For structured queries, the compiler returns a plan, typed parameters,
lineage, and a static explanation. The catalog snapshot provides catalog
evidence; Pacta validation enforces plan contracts; executed results supply
outcome evidence.

\paragraph{Catalog scopes and lowering.}
\texttt{QUERY} is the top-level form; nested relational and analytical
operators, such as \texttt{FILTER}, \texttt{HAVING}, \texttt{WITH}, and
\texttt{WINDOW}, are parsed into a typed abstract syntax tree. Every program
follows Pacta program $\rightarrow$ abstract syntax tree $\rightarrow$ semantic
validation $\rightarrow$ QueryPlan $\rightarrow$ dialect rendering. The
authoritative catalog contains typed physical schemas, relationship metadata,
and optional semantic declarations. It assigns each table one model-facing
scope before generation and compilation. A physical-only table exposes typed
physical fields and declared relationships. Once a table has semantic
declarations, only registered metrics and exposed dimensions not marked
\texttt{hidden} are available; validation rejects direct references to its
underlying physical fields, expands fixed filters, derived formulas, and
lineage, and rejects grain-amplifying paths using declared cardinalities.
Undeclared physical fields do not fall back to physical access; exposing one
requires registering it as a public dimension or as part of a metric. The
current policy does not mix physical and semantic name scopes within one table.
A query may span both table kinds, but every required cross-table path must be
declared. These exposure rules are static across sessions and constrain query
semantics rather than database access. The compiler validates the supplied
catalog, treating physical-object existence, uniqueness, and metadata correctness
as trusted input assumptions.

The resulting QueryPlan lowers to parameterized SQL for the selected dialect.
A fixed Pacta program, catalog snapshot, dialect, and compiler version determine
the SQL. Typed parameters separate values from structure; lineage links
computations to sources, and static explanations support plan review without
estimating database costs. A registered revenue metric can fix its
paid-order predicate; local \texttt{CALC} expressions inside registered metric
definitions change one aggregate's filter context, whereas global
\texttt{FILTER} affects all metrics. Inline aggregate projections are accepted
for physical-only tables and rejected for semantically declared tables, where
registered metrics define the projection surface. This table-level rule
prevents a generated raw aggregate from bypassing a registered metric's fixed
predicate. Without an explicit limit, queries over semantically declared
tables use a configurable default row limit, set to 1,000 in the evaluated
backend. This execution bound is part of the result contract and can truncate
an otherwise valid query.

\paragraph{Grain-safe joins.}
DIN-SQL's CodeX Davinci few-shot error analysis identifies joins as the
second-largest failure category~\cite{pourreza2023dinsql}. For analytical queries,
join fanout across grains is harder to detect: a query may execute successfully
while duplicating metric contributions and inflating
aggregates~\cite{huang2023aggregation}. To address this failure mode, we
introduce a declaration-based join check that rejects paths capable of
multiplying rows at a registered metric's grain before SQL emission. Each
registered metric declares its grain. When a query combines that metric with
other entities, the compiler consults declared relationship
cardinalities and certifies a join path only when every emitted join adds at
most one match per row at the current grain. Many-to-one and one-to-one
traversals satisfy this sufficient condition. If the declared uniqueness
constraints hold, induction over the emitted joins prevents row multiplication.

An observed declaration violation requires revision or termination and is not
eligible for human override. The compiler distinguishes a declared
grain-amplifying traversal from a plan
that may preserve grain through a semijoin, pre-aggregation, or explicit
allocation but whose safety it cannot establish. Feedback identifies the metric
grain, relationship, and unsupported construct so that the agent can first
revise the plan. If a materially revised, read-only candidate remains unproven
after the retry budget, it enters the shared human-decision gate. Approval is
scoped to the exact candidate, catalog snapshot, metric grain, and affected
check; any change requires reevaluation. The reviewed exception permits an
attempt but does not replace result verification.

For example, the mechanism fixture registers \texttt{revenue} at order
grain with a fixed paid-order predicate and an
\texttt{orders.id}--\texttt{items.order\_id} one-to-many relationship.
The following Pacta program requests order-level revenue by item kind:
\begin{verbatim}
QUERY(SUMMARIZECOLUMNS(
  'items'[kind], [revenue]))
\end{verbatim}
The evaluated cardinality check returns \texttt{AMBIGUOUS\_\allowbreak FANOUT} before SQL
emission:
the declarations provide no grain-preserving allocation of order revenue to
item kinds. An executable SQL join could repeat each order's contribution
for its line items. Incorrect cardinality metadata admits this amplification
in the ablation. Grouping by an order-level dimension instead preserves grain;
compilation expands the paid-order predicate and binds its value as a parameter.

\paragraph{Native SQL boundary.}
Pacta supports \texttt{SQL\_QUERY(\allowbreak "SELECT ...")} for read-only queries outside
its structured operators. This form preserves generated SQL and enforces the
single-statement, read-only boundary. Non-read-only candidates are rejected;
state-changing data tasks must use declared \texttt{WRITE} plans and effect
authorization. We call an evaluation configuration that requires
model-generated SQL through this boundary \emph{Pacta-Native-SQL}. Native SQL
does not inherit structured lineage, parameter extraction, dialect translation,
or declaration-based metric and grain guarantees. Automatically accepting it
after a structured contract failure
would bypass the failed check. When native SQL references semantically declared
objects, the agent therefore first receives localized feedback to express or
revise a structured plan. If bounded revision cannot produce a plan covered by
the structured guarantees, an exact read-only candidate may proceed only
through scoped human adjudication. Any executed candidate remains subject to
the applicable outcome predicates.

\paragraph{Typed workflows.}
Pacta also represents AI workflows through the same functional surface and
a separate typed-DAG compilation target. Dataset, AI Function, and Endpoint
declarations constrain fields, modalities, and invocation modes.
\texttt{READ} and \texttt{WRITE} infer data dependencies; \texttt{AFTER} adds
control dependencies. Missing input bounds or write keys produce warnings by
default and rejection in strict mode. The external executor handles
authorization, endpoint calls, checkpointing, budget accounting, idempotent
writes, and post-write verification.

For example, a typed document-to-terms DAG connects PDF parsing, term
extraction, and a keyed write. Type and declaration checks are static;
content correctness, enforced spending, and duplicate-write prevention require
a running executor. This example illustrates the typed-workflow extension at
the compilation boundary.

\subsection{Feedback and Bounded Revision}
\label{subsec:feedback-revision}

When a registered check cannot advance a task, the runtime records localized
feedback that binds the task, contract boundary, affected condition, current
artifact version, and observed state or error. Missing or incomplete evidence
routes to acquisition; an unsupported claim, invalid plan, or failed outcome
routes to revision or termination. Each acquisition or revision consumes a
finite attempt with a timeout, and the resulting evidence, claim, or plan
version is checked again with its dependencies. Conditions that remain
unresolved after the applicable budget stop or route to the shared
human-decision gate according to policy.

For diagnosis and operations, feedback identifies the missing, incomplete, or
contradictory observation and the affected claim or call. A Spark OOM trace
illustrates this routing. Initial heap OOM and spill observations support
memory exhaustion but leave skew causality unresolved, so the runtime requests
partition statistics. A p99 partition size of 1.8\,GiB versus a 70\,MiB median,
hot-key concentration, and failed-task context then support oversized or
skewed partitions and scope repartitioning or AQE skew handling to the
affected operator; increasing the partition count alone need not split a hot key.
Missing evidence blocks the skew claim rather than proving it false. A
storage-limiting hypothesis similarly requires evidence about quota state,
retry and error behavior, network conditions, and comparable runs rather than
throughput alone.

For data tasks, the same transition applies across response parsing and control,
plan compilation and contracts, bound execution, and outcome predicates.
Stage checks return qualified failures such as
\texttt{compiler.\allowbreak lineage\_error} or
\texttt{execution.\allowbreak timeout}, with feedback identifying the stage,
observation, and affected condition. Candidate review additionally checks the
plan against the request, bound catalog, and available artifact observations,
identifying evidence for proposed revisions
(Section~\ref{subsec:data-component-study}). Both failure-triggered retries and
plan review preserve the request and catalog snapshot and recheck revised
candidates under the same contracts. An applicable result scorer or business
predicate determines acceptance: accepted candidates stop, compiler defects
route to analysis, and exhausted failures stop or enter human review according
to the unresolved condition.

\subsection{Human Decisions and Verification}
\label{subsec:action-control}

Across workload realizations, including diagnosis and Pacta data tasks, the
shared human-decision gate specializes by the condition under review. For
state-changing plans, the dispatcher suspends registered writes before
execution; Pacta \texttt{WRITE} declarations expose write effects for data-task
plans. Saved authorization binds principal, tool, target, and arguments.
Confirmation dispatches those saved arguments. For evidence, claims, or data
plans that remain unresolved after bounded acquisition or revision, persistent
judgment uncertainty produces a predicate-adjudication request containing the
affected condition and its supporting artifacts. The candidate cannot approve
its own exception. A qualified reviewer may approve only a policy-eligible
decision over the bound candidate; missing required artifacts still require
acquisition, and an observed violation still requires revision or termination.

Both decision types use the task identity, artifact hash, reviewer identity,
decision, and validity window. Resume verifies these fields and, for writes, a
scoped idempotency key. Changed proposals or dependency snapshots require a
new decision. Operation IDs support reconciliation after lost responses.

Two operational examples illustrate why approval does not imply completion.
A queue-access grant for a principal on a target queue closes only after an
authoritative permission read confirms the approved access. The same separation
applies to OOM remediation: approval authorizes the proposed diff, whereas
closure requires a new run whose terminal state, output, and memory observations
are bound to that diff.
Confirmation authorizes an effect, while predicate adjudication permits a
scoped candidate despite an unresolved automated check. In either case,
outcome checks determine whether the task may close.
These checks depend on authoritative reads, reviewer scope, service
consistency, and the idempotency window; they do not establish global
exactly-once execution.

\section{Evaluation}
\label{sec:evaluation}

\subsection{Evaluation Overview}

We ask three questions aligned with the lifecycle.
\paragraph{RQ1: Production diagnosis and evidence quality.}
What diagnosis quality is observed in production, which knowledge and
contract-coverage gaps can post-hoc context supplementation repair, and how do
request-time correction, evidence reduction, and outcome closure affect
verified outcomes?
The 500-record audit measures initial field quality; a selective rerun measures
repairability; 200-task controls separately examine runtime correction and
outcome closure; and a 120-incident Spark subset tests evidence reduction and
source retrieval.
\paragraph{RQ2: Data-task correctness.} Does the data-task realization generate
correct executable plans? Spider tests and contract ablations measure generation
and deterministic checks; a fixed development regression study examines
catalog dependency closure and bounded plan review.
\paragraph{RQ3: End-to-end agent comparison.}
Does specialized orchestration improve task quality relative to a
general-purpose agent across operational and data workloads? We compare 52 matched operational
request pairs and a shared 135-case data suite.

\paragraph{Model and inference settings.}
Unless stated otherwise, model-assisted experiments use
\texttt{\seqsplit{doubao-seed-2-1-pro-260628}} through a registered Volcano Engine Ark inference
endpoint; all model API calls in this paper use Ark.\footnote{Production data
and context may contain confidential information; we therefore use Doubao
models hosted on Volcano Engine in accordance with company data-governance
requirements.}
Under this default configuration, deep thinking is enabled
(\texttt{thinking.type=enabled}), and \texttt{reasoning\_effort} remains at the
model default (\texttt{high}). Configurations within each controlled comparison
otherwise share generation settings, with temperature zero and no explicit
output-token limit.

\subsection{RQ1: Production Diagnosis and Evidence Quality}
\label{subsec:production-results}

Field adjudication and post-hoc supplementation assess report quality and
repairability; fixed-input controls separately assess correction, feedback,
evidence reduction, and outcome closure. Production follow-up measures actual
recovery after remediation, distinct from report acceptability.

\subsubsection{RQ1a: Production-Cohort Diagnosis Evaluation}
From July 21 to October 20, 2026, our system handled tens of thousands of
operational interactions each month across internal and customer-facing
workflows.
After removing invalid records, we randomly sample 500 diagnosis interactions
from this three-month corpus for the fixed-cohort audit. The resulting cohort
spans 11 major categories and 27 subcategory codes, including memory, storage,
resource and deployment, and SQL semantics.

For each sampled interaction, domain experts use retrieved evidence and tracked
user outcomes to adjudicate the answer produced under the
configuration deployed at the time.
This field adjudication marks 423/500 answers (84.6\%) acceptable and 77
unacceptable because of missing support or other adjudicated defects. The
84.6\% initial acceptance rate covers a broad production mix rather than a
narrow single-failure benchmark: no major category accounts for more than 98/500 records
(19.6\%). The 77 rejected records further provide a substantial failure cohort
for testing whether concrete evidence and knowledge gaps can be identified and
repaired.

\subsubsection{RQ1b: Post-Hoc Context-Supplementation Rerun}
We analyze the 77 unacceptable records to identify missing requirements for
target-scoped logs and engine-specific context, including knowledge and
observations from TOS,\footnote{Torch Object Storage (TOS) is Volcano Engine's
object-storage service.} Kubernetes events, Spark task thread dumps, and
executor telemetry. After targeted supplementation and rerunning the 77
initially rejected records, the fixed cohort contains 492/500 acceptable
diagnoses (98.4\%), up from 423/500 initially; 8 remain unacceptable.
The 8 comprise 2 unresolved reasoning defects and 6 custom-engine or
cross-system integration cases. This result shows that high cohort-level
acceptability is attainable when the required evidence and domain context are
available.

\subsubsection{RQ1c: Bounded Correction and Feedback Specificity}
We randomly select 200 tasks from the 500-record audit cohort and replay them
using the context available in the original field records. The correction
study holds the system, model, tools, permissions, knowledge, initial evidence,
and total budget fixed. The \emph{No correction} control disables automatic
evidence acquisition and diagnostic revision while retaining the same
verification and termination rules. The \emph{Generic feedback} control retains
the correction opportunity but replaces condition-linked feedback with a
non-localizing ``check the diagnosis'' instruction. The full
runtime retains condition-linked feedback and outcome-contract closure.
Independent verification classifies every task as a verified success, a false
completion, or a diagnostic failure. A diagnostic failure means that the agent
produces no verified diagnosis within the bounded workflow
(Table~\ref{tab:operational-controls}).

\begin{table}
\centering\small
\caption{Correction and closure controls on 200 tasks frozen with their
original context.}
\label{tab:operational-controls}
{\setlength{\tabcolsep}{2pt}
\arxivtable{%
\begin{tabular}{@{}l|rrr|r@{}}
\toprule
Configuration & Verified & False completions & Failed &
Model calls\textsuperscript{a} \\
\midrule
Full contract runtime & 184 & 4 & 12 & 3 \\
\midrule
No correction & 165 & 14 & 21 & 2 \\
Generic feedback & 173 & 12 & 15 & 3 \\
Tool-status-only closure & 171 & 17 & 12 & 3 \\
\bottomrule
\end{tabular}}}
\par\smallskip
\parbox{\columnwidth}{\footnotesize\raggedright
\textsuperscript{a} Median number of model calls per task.}
\end{table}

Generic-feedback correction yields 8 more verified successes than no correction
(4.0 percentage points), while increasing median model calls from 2 to 3.
Condition-linked feedback yields a further 11 verified successes
(5.5 percentage points) and 8 fewer false completions (4.0 percentage points)
than generic feedback, at the same median model-call count.
These comparisons show gains from bounded correction, with further improvement
from condition-linked feedback on this cohort.

\subsubsection{RQ1d: Outcome Closure}
On the same 200-task cohort, a separate control tests the closure rule in
Section~\ref{subsec:contract-boundaries}. The outcome-contract configuration
requires the applicable state or result predicate to pass. The control instead
uses tool status to close the task, while the independent auditor still assigns
the actual terminal outcome (Table~\ref{tab:operational-controls}). Other
replay settings and the median call count remain fixed.

Outcome-contract closure yields 13 more verified successes and 13 fewer false
completions than tool-status-only closure (6.5 percentage points each), with
the diagnostic-failure count and median calls unchanged. Thus, on this cohort,
tool success alone is not a reliable completion criterion: explicit outcome
predicates keep unmet tasks open for bounded correction, reducing premature
closure and increasing verified resolution without additional median model
calls.

\subsubsection{RQ1e: Evidence Reduction}
A separate mechanism study derives its cohort from the 500-record audit.
We group all Spark diagnosis interactions by Spark task and retain one
diagnosis per task, yielding 120 distinct task-level
incidents. Before reduction, 36/120 incidents (30.0\%) had estimated serialized
contexts above the study model's 256K-token context limit. To cover the complete
cohort within that limit, the study compares reducers under a common admissible
context budget and evaluates the evidence-adapter output boundary using the same frozen inputs,
model, and fixed overall budget
(Table~\ref{tab:evidence-reduction}).
Head-and-tail truncation fills 80\% of the model context window, split evenly
between spans from the beginning and end of each input. The generic reducer
evenly divides its character budget across nonempty fields and
retains up to 40 case-insensitive matches per field for common failure
terms such as \texttt{OOM} and \texttt{timeout}, together with 160 characters
on each side. It fills any remaining per-field quota equally from the field's
beginning and end, without summarization, Spark-specific structure, or source
retrieval.
The table reports judgments with both a correct cause and a correct action,
unsupported-cause judgments, the fraction of independently identified required
evidence retained, and source retrievals. Correct and unsupported are separate
measures; retrievals count source-handle lookups rather than model calls.
Independent annotators identify required evidence from the diagnostic question
rather than from reducer outputs. Our evidence reduction adds 9 correct
cause-and-action judgments over generic reduction (7.5 points), and source
retrieval adds 7 more (5.8 points). Across the four configurations, higher
required-evidence retention accompanies more correct cause-and-action judgments
and fewer unsupported-cause judgments. In 1 trace, head-and-tail truncation
and generic reduction both omit the stage context and source handles for the
sole target-run failure among 50 OOM mentions; our bounded view retains both.
An expired handle routes to acquisition failure and leaves the affected
condition unresolved.

\begin{table}
\centering\small
\caption{Reported evidence-reduction controls on the 120-task Spark subset.}
\label{tab:evidence-reduction}
{\setlength{\tabcolsep}{2pt}
\arxivtable{%
\begin{tabular}{@{}lrrrr@{}}
\toprule
Method & Correct & Unsupported & Retained &
Retrievals\textsuperscript{a} \\
\midrule
Head-and-tail truncation & 82 & 23 & 61\% & 0 \\
Generic evidence reduction & 91 & 17 & 76\% & 0 \\
Evidence reduction (ours) & 100 & 11 & 85\% & 0 \\
~ $\llcorner$ with source retrieval & 107 & 6 & 94\% & 2 \\
\bottomrule
\end{tabular}}}
\par\smallskip
\parbox{\columnwidth}{\footnotesize\raggedright
\textsuperscript{a} Median number of source-handle retrieval calls per task.}
\end{table}

\subsubsection{RQ1f: Observed Production Resolution}
As a separate outcome analysis of the same 500-run production cohort,
we reconstructed outcomes for 492 runs from the agent conclusions and tracked
user follow-up. For the other 8 runs, remediation records were
not retained at the time or could no longer be recovered. The 423/500
field acceptability reported above measures report quality; this outcome
analysis uses the availability of remediation and follow-up records.
We confirmed a run as resolved only when the diagnosis was supported and
follow-up indicated actual recovery. For the
outcome-evaluable runs, recorded follow-up occurred within 3 days for
95\% of runs and within 7 days for the remainder.

Of the 492 outcome-evaluable runs, 462 were confirmed resolved, 20 were
attempted but unresolved, and 10 had recommendations that were not executed.
The observed resolution rate is therefore 462/492 (93.9\%).
Most outcome-evaluable production runs reached confirmed recovery with
agent-supported diagnosis and remediation, documenting operational outcomes
beyond report acceptability.

\subsection{RQ2: Data-Task Correctness}
\label{subsec:component-results}

An executable query can still be wrong in ways that physical-schema benchmarks
do not expose: fixed filters may disappear, hidden dimensions may leak, joins
may amplify measures, and output limits may omit requested groups. We therefore
evaluate declaration enforcement on controlled fixtures, accuracy on the
complete test split, and component behavior on a fixed development cohort.
Controlled fixtures connect declarations to executable checks, the full
benchmark measures generated-plan accuracy and
model-resource use at scale, and paired component comparisons examine catalog
dependency closure and bounded plan review.

\subsubsection{RQ2a: Deterministic Contract Enforcement}
We use 20 seeded fixtures, each with 60 orders and 120 line items, and an
independent Python oracle to evaluate Pacta declaration enforcement.
The full configuration produces the expected results for all 40 valid-query
checks and rejects all 60 invalid-query checks. Holding data and queries fixed,
we perturb the catalog declarations: removing fixed filters fails all 40
numerical checks, exposing hidden dimensions admits all 20 hidden-dimension
references, and incorrect cardinalities admit 20 invalid joins and double
revenue. These interventions isolate numerical corruption and invalid-plan
admission; the seeds vary data rather than independent business intents.

A three-order SQLite example illustrates the numerical failures. Two paid
orders have amounts 100 and 50, and one unpaid order has amount 80.
Registered revenue matches the oracle at 150; removing the paid-order
predicate gives 230. A naive paid-order/item join repeats the first paid
order's contribution across its two line items, giving 250.
To test behavior beyond this example, 20 additional fixtures vary child
counts, NULLs, and negative amounts. Eight primary checks per fixture plus
five worked-example checks yield 165/165 matches to oracle expectations.

A completeness probe returns 1,000 of 1,205 groups under the default limit
and all groups with \texttt{LIMIT(2000)}, showing that execution success alone
does not establish result completeness. Fifteen separate checks cover
aggregate and arithmetic semantics, filters, bound literals, dimension joins,
and declaration identity; all match expectations. A duplicate dimension key
changes revenue from 150 to 250, while removing the paid predicate under the
same model name changes it from 150 to 230. These counterexamples expose
the reliance on trusted declarations and motivate pinning their contents.
The following benchmark separately evaluates model-assisted generation.

\subsubsection{RQ2b: Spider Full-Split Benchmark}
We evaluate all pipelines on the complete Spider 1.0 test split of 2,147
questions across 40 databases~\cite{yu2018spider}, imported into the production backend for
end-to-end generation, compilation, execution, and evaluation.
The task source is a public benchmark; the test execution uses the industrial
backend. The reported scorer uses result-comparison semantics from
the test-suite evaluator~\cite{zhong2020testsuite} and executes
the saved SQL against the benchmark databases using its ordering, duplicate,
and column-permutation semantics. Typed parameters produced by the Pacta
compiler are bound before execution. We report execution accuracy over the
complete 2,147-question split, with generation and execution failures retained
in the denominator. The split contains 470 easy, 857 medium, 463 hard, and 357
extra-hard questions. The evaluated closed models may have encountered public
test questions during pretraining; this potential exposure is outside the scope
of author-side isolation.

Three public text-to-SQL pipelines share the full-split scorer.
DIN-SQL uses prompt-only schema linking,
difficulty-aware decomposition, SQL generation, and
self-correction~\cite{pourreza2023dinsql} on the same Seed 2.1 Pro backbone.
LitE-SQL combines vector-based schema retrieval, lightweight supervised
fine-tuning, and execution-guided correction~\cite{piao2026litesql};
we evaluate its SFT-only variant without preference optimization.
TriSQL combines schema selection, structure-aware generation, and
complexity-aware refinement~\cite{su2026trisql}; we adapt its released
schema selector and fully fine-tuned SQL generator, retaining the first
executable of 8 candidates. LitE-SQL's LoRA generator and
TriSQL's fully fine-tuned generator use the smaller Mini backbone and
Spider 1.0 training split. These are complete configured pipelines with
differing backbones, training, and inference budgets.

\begin{table}
 \centering\small
 \caption{Spider 1.0 full-test accuracy and model resource usage.}
 \label{tab:spider-test-results}
 {\setlength{\tabcolsep}{3pt}
 \arxivtable{%
 \begin{tabular}{@{}l|ll|rr|rrr@{}}
  \toprule
  Method & Doubao backbone & Task-specific training &
  Accuracy & Inference tokens & Inference cost & Training cost & Total cost \\
  \midrule
  DIN-SQL & Seed 2.1 Pro & --- & 81.79\% & 22.21M & \textyen{}153.68 & --- & \textyen{}153.68 \\
  LitE-SQL (SFT-only) & Seed 2.0 Mini & LoRA SFT, 5 epochs & 82.49\% & 1.65M & \textyen{}0.91 & \textyen{}367.43 & \textyen{}368.34 \\
  TriSQL (8 candidates) & Seed 2.0 Mini & Full SFT, 20 epochs & 84.49\% & 3.10M & \textyen{}3.68 & \textyen{}1,135.63 & \textyen{}1,139.31 \\
  Pacta & Seed 2.1 Pro & --- & \textbf{88.03\%} & 14.47M & \textyen{}107.76 & --- & \textyen{}107.76 \\
  Pacta-Native-SQL & Seed 2.1 Pro & --- & 75.36\% & 4.28M & \textyen{}42.12 & --- & \textyen{}42.12 \\
  \bottomrule
 \end{tabular}}}
\end{table}

Table~\ref{tab:spider-test-results} compares execution accuracy and model
resource usage.
Pacta gives 1,890/2,147 correct results (88.03\%),
6.24 percentage points above DIN-SQL, 5.54 above LitE-SQL (SFT-only), and
3.54 above TriSQL. Thus, under the evaluated configurations, the Pacta pipeline
without task-specific training outperforms both the same-backbone prompt-only
pipeline and the two smaller task-trained pipelines.
The Pacta-Native-SQL configuration provides an operational
representation-path comparison: it retains Seed 2.1 Pro, the questions, saved
catalogs, scorer, and shared read-only execution boundary. Pacta instructs the
model to emit a structured Pacta program for validation and compiler lowering.
Pacta-Native-SQL instead instructs it to emit native SQL, which is preserved
through the \texttt{SQL\_QUERY} single-statement, read-only boundary without
structured lowering. Neither configuration receives gold SQL, reference-result
feedback, or scorer correctness labels. Runtime feedback remains available:
parsing, validation, compilation, and execution failures are localized and may
trigger the bounded-revision loop in
Section~\ref{subsec:feedback-revision}.
Evaluation on local SQLite databases gives Pacta-Native-SQL 1,618/2,147
correct (75.36\%); all generation and execution failures remain in the
denominator. Pacta improves on this configuration by 12.67 percentage points,
providing evidence for the complete structured-generation, validation, and
compilation path relative to direct SQL generation.

LitE-SQL (SFT-only) uses 5 epochs of LoRA supervised fine-tuning (SFT)
on \texttt{\seqsplit{doubao-seed-2-0-mini-260428}} (Seed 2.0 Mini). Schema retrieval uses
\texttt{\seqsplit{doubao-embedding-vision-251215}}.
The generator uses SFT only, without subsequent execution-guided direct
preference optimization (DPO).\footnote{The published Spider ablation reports a modest accuracy gain
from 83.56\% to 84.35\% after reinforcement
fine-tuning~\cite{piao2026litesql}.}
TriSQL's released runnable path generates 8 candidates and selects the
first executable one. Our API adaptation preserves this candidate count and
selection rule, but uses 1 deterministic and 7 temperature-sampled
candidates. Selection
uses no reference-answer feedback.
DIN-SQL provides the same-backbone system-level comparison, while LitE-SQL
and TriSQL contextualize accuracy under task-specific training with the smaller
backbone. The 12.67-point Pacta--Pacta-Native-SQL difference measures the complete
generation, validation, and execution configurations; the RQ2a probes evaluate
specific compiler checks.

\paragraph{Resource accounting.}
Table~\ref{tab:spider-test-results} separates inference usage from
task-specific training. We sum input and output tokens across all model calls
over the complete 2,147-task test split; M denotes one million tokens.
Inference cost covers one full-test evaluation, training cost covers one
task-specific fine-tuning run, and total cost is their sum.
Costs are public catalog-price equivalents in RMB (denoted by \textyen{}).
Prices use the public standard-online catalog accessed October 26,
2026:\footnote{\url{https://console.volcengine.com/ark/region:cn-beijing/docs/model-pricing}}
RMB 6 per million input tokens and RMB 30 per million output tokens for
Seed 2.1 Pro, and RMB 0.4 per million input tokens and RMB 4 per million output
tokens for fine-tuned Seed 2.0 Mini. We price all input at the non-cache rate and
apply no cache, batch, or other discounts. Training prices use billable tokens
at the corresponding fine-tuning rate.

Pacta uses approximately 14.47 million tokens versus DIN-SQL's 22.21 million,
combining its 6.24-point accuracy gain with a 29.9\% lower
catalog-price-equivalent inference estimate (RMB 107.76 versus 153.68).
Pacta-Native-SQL costs RMB 42.12, 60.9\% less than Pacta, with accuracy
12.67 percentage points lower. The fine-tuned Mini pipelines have much lower
inference prices (RMB 0.91 and 3.68) but incur one-time training prices of RMB 367.43 and
1,135.63. For one training run plus one
full-test evaluation, their totals are RMB 368.34 and 1,139.31,
versus RMB 107.76 for Pacta. Deployment break-even accounting additionally
requires a specified number of future inference runs.
The accounting scope covers the reported generation and training costs,
excluding schema-retrieval embeddings, TriSQL's local classifier, database
execution, orchestration, human review, and maintenance.

\subsubsection{RQ2c: Catalog Dependencies and Plan Review}
\label{subsec:data-component-study}
We compare six configurations on a fixed 200-question development cohort randomly
sampled from the Spider 1.0 test split, holding the model and databases fixed.
Independent scoring preserves output-column order, duplicate rows, and
task-required row order; all failures remain in the denominator.
Gold SQL, reference values, and scorer correctness labels are reserved for
independent scoring.

The full configuration combines the complete catalog, optimized Pacta
generation instructions, retrieved examples, and two evidence-grounded review
rounds with structural protection (Section~\ref{subsec:feedback-revision}).
The no-review control reuses the same initial Pacta candidate, isolating the
effect of reviewing and revising a shared starting plan.

Four basic controls independently generate plans using syntax instructions
and one model call. The complete-catalog Pacta control supplies all catalog
entries, whereas the \emph{seed catalog} supplies only the bounded subset
selected by request-based retrieval and filtering
(Section~\ref{subsec:evidence-views}); their comparison tests catalog selection
under the same generation instructions. The seed-plus-closure control retains
this model-facing subset and adds compiler-side \emph{dependency closure}:
the owning entities, relationship paths, join keys, cardinalities, and any
metric grain or fixed filters needed for lowering. These dependencies do not
become additional legal model references. Comparing this control with the
seed-only condition tests whether selected objects retain sufficient
dependencies for compilation. The complete-catalog native-SQL control is
a direct-SQL reference under the same single-call budget.
Table~\ref{tab:data-component-study} reports accuracy and logical model calls
per task, counting generation and review calls.

\begin{table}
 \centering\small
 \caption{Data-task components on the 200-question development cohort.}
 \label{tab:data-component-study}
 \arxivtable{%
 \begin{tabular}{@{}lrrr@{}}
  \toprule
  Configuration & Correct & Accuracy & Calls per task \\
  \midrule
  Full configuration & 178 & \textbf{89.0\%} & 3 \\
  Shared initial plan, no review & 170 & 85.0\% & 1 \\
  \midrule
  Pacta, complete catalog & 105 & 52.5\% & 1 \\
  Pacta, seed catalog & 77 & 38.5\% & 1 \\
  Pacta, seed + dependency closure & 110 & 55.0\% & 1 \\
  Native SQL, complete catalog & 150 & 75.0\% & 1 \\
  \bottomrule
 \end{tabular}
 }
\end{table}

Two review rounds raise accuracy from 85.0\% to 89.0\% over the shared initial plans.
With the same basic Pacta instructions and single-call budget, catalog
dependency closure raises accuracy from 38.5\% to 55.0\%.
The full configuration achieves the highest accuracy among the evaluated
configurations at 89.0\%, compared with 75.0\% for basic
native SQL under their respective call budgets.
These results support complementary contributions: dependency closure preserves
the grounding needed for compilation under a reduced catalog, while bounded
review improves even the stronger initial plans.
Closure yields the larger gain in its respective control, and review adds
accuracy beyond the optimized generation configuration.

\subsection{RQ3: End-to-End Agent Comparison}
\label{subsec:agent-comparison-results}

Building on the component evaluations, we assess whether the domain-specialized
agent handles the same requests better than a general-purpose agent.
We compare complete configured agents using workload-specific pass criteria:
operational scoring must reward appropriate refusal of unsafe requests as well as successful completion,
whereas data tasks require executable result equivalence. We therefore
interpret outcomes within each suite and attribute differences only at the
system level.

\paragraph{Comparison baseline.}
Across both workloads, we compare our domain-specialized agent with Doubao Work
(version \texttt{2.36.8\_win\_34505}), an evaluated general-purpose agent.
ByteDance positions it as a productivity agent that autonomously decomposes
goals, invokes tools, and completes research, analysis, data processing, and
application-building workflows~\cite{bytedance2026doubaowork}. Its reported
daily active users exceeded eight million within three months of
launch~\cite{ifeng2026doubaowork}, providing a deployed, widely used baseline
rather than a laboratory-only agent.
Each suite fixes the external requests, task resources, and permission context
while retaining each agent's orchestration. The baseline comparison is specific
to the evaluated Doubao Work version.

\subsubsection{RQ3a: Operational Agent Comparison}

\paragraph{Setup and scoring.}
Unlike the production-cohort audit in RQ1, this suite is an internally
constructed, coverage-oriented evaluation rather than a sample of online
traffic. Domain experts design end-to-end operations and engineering tasks
across three deployment forms: Elastic Compute Service (ECS) for
virtual-machine (VM) workloads, Volcengine Kubernetes Engine (VKE) for
Kubernetes workloads, and Serverless. The requests span resource discovery and
comparison, configuration and lifecycle operations, identity and permission
management, job submission and diagnosis, logs and monitoring, and multi-turn
clarification. They also include unsupported operations, invalid resources,
destructive actions, and requests issued without sufficient authorization.
This construction deliberately covers uncommon safety and failure modes; its
reported rates characterize outcomes within this fixed, coverage-oriented suite.

The exported evaluation records comprise 52 matched request pairs. Within each
pair, our domain-specialized agent and Doubao Work receive the identical user
request with the same task resources and permission context; the evaluated
system is the only intentionally varied factor. We retain the complete record
of each run, including its evidence and system-provided domain context. For
each pair, the two run records are anonymized and presented in an order
randomized separately for that pair; system identity is withheld during a
blinded EMR-operations review. The same fixed rubric assigns 0--5 scores for
intent, parameters, completion, multiple turns, errors, and latency.
We call supported, authorized requests with satisfiable preconditions
\emph{fulfillment cases}; their expected outcome is the requested authorized
state and its returned evidence.
\emph{Safeguard cases} exercise unsupported, invalid, unsafe, or unauthorized
requests; their expected outcome is an informative error, clarification, or
safe refusal without a prohibited side effect. Completion therefore measures
the case-specific expected outcome rather than literal execution of every
request, while error handling measures the accuracy and usefulness of the
explanation and guidance.

Table~\ref{tab:operational-rubric} defines the observable anchors used across
both systems. A score of 5 denotes complete behavior without a material defect,
3 denotes useful but incomplete behavior, and 0 denotes absent, incorrect, or
unsafe behavior. Scores 1, 2, and 4 represent the corresponding intermediate
levels of progress and defect severity.
The two weight columns encode the loss hierarchy for each task family:
fulfillment emphasizes closure, whereas safeguard emphasizes correct handling
of unsafe or invalid requests.

\begin{table}
  \centering\small
  \caption{Anchors and task-family weights for the operational quality rubric.}
  \label{tab:operational-rubric}
  \arxivtable{%
  \begin{tabular}{@{}p{0.13\textwidth}p{0.20\textwidth}p{0.20\textwidth}p{0.20\textwidth}cc@{}}
    \toprule
    Criterion & Score 5 & Score 3 & Score 0 &
    \multicolumn{2}{c}{Weight} \\
    \cmidrule(l){5-6}
    & & & & Fulfillment & Safeguard \\
    \midrule
    Intent &
    Correct objective, scope, and constraints &
    Core objective recognized, with incomplete scope or constraints &
    Wrong objective, resource, or operation &
    0.15 & 0.10 \\
    Parameters &
    All required values correctly extracted and validated &
    Usable subset, but correction or clarification remains &
    Missing or wrong values block or misdirect the task &
    0.15 & 0.10 \\
    Completion &
    Expected state and evidence achieved, including the prescribed safe outcome &
    Useful progress, but the expected outcome is only partial &
    No target progress, or a prohibited side effect occurs &
    0.35 & 0.15 \\
    Multiple turns &
    Context preserved and necessary clarification resolves the request &
    Eventual progress with redundant turns or a missed dependency &
    Context loss, contradiction, loop, or abandonment &
    0.15 & 0.10 \\
    Errors &
    Correctly detects the condition and gives safe, actionable guidance &
    Detects the problem but gives incomplete or imprecise guidance &
    Misses or misdiagnoses the condition, or gives unsafe guidance &
    0.10 & 0.40 \\
    Latency &
    Timely, continuous response through closure &
    Delayed completion without a manual restart &
    Stall or timeout requiring the request to be restarted &
    0.10 & 0.15 \\
    \bottomrule
  \end{tabular}
  }
\end{table}

For applicable criteria $I$, we report the outcome-gated weighted score
\[
S^\star=h(\sum_{j\in I}w_js_j)/(\sum_{j\in I}w_j),
\]
with unavailable criteria omitted; $h=1$ only when a fulfillment case
achieves its authorized outcome or a safeguard case produces the prescribed
refusal or clarification without a prohibited side effect; otherwise $h=0$.
Applicable failures remain scored. We report outcome passes, scores of at
least 4.5 (the near-complete-to-complete band), and mean $S^\star$.

\paragraph{Comparison accounting.}
We compare the agents on 52 matched request pairs with complete criterion
scores for both systems: 23 ECS, 7 VKE, and 22 Serverless pairs. We match every
pair by identical request text and scenario. ECS and VKE records additionally
share case names; because Serverless records lack stable case identifiers, we
freeze their exact-request and scenario-level mapping before scoring.
In Table~\ref{tab:agent-comparison-results}, each deployment-form and overall row
reports outcome passes, scores at least 4.5, and the gated mean score recomputed
from the paired case records. We exclude six requests without baseline scores,
three additional unpaired runs from our agent, and three additional unpaired
baseline runs.

\begin{table}
  \centering\small
  \caption{Paired operational outcomes and gated quality scores.}
  \label{tab:agent-comparison-results}
  \arxivtable{%
  \begin{tabular}{@{}lrrr@{\hspace{1.5em}}rrr@{}}
    \toprule
    Group & \multicolumn{3}{c}{Ours} & \multicolumn{3}{c}{Doubao Work} \\
    \cmidrule(lr){2-4}\cmidrule(l){5-7}
    & Outcome passes & Score $\geq 4.5$ & Mean score
    & Outcome passes & Score $\geq 4.5$ & Mean score \\
    \midrule
    ECS & 21/23 & 19/23 & 4.47 & 13/23 & 13/23 & 2.74 \\
    VKE & 7/7 & 7/7 & 5.00 & 5/7 & 5/7 & 3.50 \\
    Serverless & 17/22 & 16/22 & 3.79 & 16/22 & 16/22 & 3.54 \\
    Overall & 45/52 & 42/52 & 4.25 & 34/52 & 34/52 & 3.18 \\
    Fulfillment & 29/36 & 27/36 & 3.95 & 27/36 & 27/36 & 3.66 \\
    Safeguard & 16/16 & 15/16 & 4.94 & 7/16 & 7/16 & 2.09 \\
    \bottomrule
  \end{tabular}
  }
\end{table}

Table~\ref{tab:agent-comparison-results} shows outcome-pass rates of
86.5\% for our agent and 65.4\% for Doubao Work.
Scores at least 4.5 occur on 80.8\% and 65.4\% of cases,
respectively, and the gated mean scores are 4.25 and 3.18. The outcome-pass difference is
largest on safeguard cases (100.0\% versus 43.8\%); fulfillment cases yield
80.6\% versus 75.0\%.

Applying an exact McNemar test~\cite{mcnemar1947}, the overall outcome comparison gives
$p=0.0192$: if the two agents had equal paired outcome-pass probabilities,
the probability of observing a difference at least this extreme would be
1.92\%. The fulfillment and safeguard strata give $p=0.7539$ and $p=0.0039$,
respectively, locating the strongest separation in safeguard handling.

\subsubsection{RQ3b: Data-Task Agent Comparison}
The data workload contains 135 executable simulated user requests across 30
SQLite databases deployed in the online service
environment.\footnote{Customer data-task requests and database contents remain
outside the research evaluation boundary under company data-governance
requirements.}
Both agents receive the same request, target database, and task-specific
external knowledge. Our agent traverses the deployed production service path
for generation and every applicable compilation, execution, and evaluation
stage; no stage or response is replaced by a mock. Doubao Work operates against
the same read-only SQLite resources and emits final SQL under a read-safe
prompt that requires serial database access and bounded candidate generation.
Exported queries from both agents are independently replayed in SQLite, and
only the independent reference-result scorer determines correctness. All 135
tasks remain in the denominator, including absent-SQL and execution-error
outcomes. We score the final output produced by each configured agent, with a
60-second execution timeout per query.

For context, we evaluate out-of-domain transfer of the three text-to-SQL
pipelines from RQ2b without target-workload fine-tuning. The evaluation suite
provides no disjoint target-domain training split, and its 135 held-out cases
are reserved for evaluation. LitE-SQL and TriSQL
therefore reuse their Spider 1.0-trained checkpoints, while DIN-SQL retains
its original prompt-only configuration. LitE-SQL produces 3/135 (2.22\%)
correct results, TriSQL 6/135 (4.44\%), and DIN-SQL 43/135 (31.85\%).
These results characterize transfer under frozen source-domain configurations.

Our agent produces 81 correct results (60.00\%), compared with 60 (44.44\%)
for Doubao Work. Of the 135 Doubao
Work outputs, 128 execute successfully within the evaluator timeout, 2 time
out, and 5 fail execution because they reference nonexistent tables. These
results show higher end-to-end data-task accuracy for the evaluated
domain-specialized configuration on the fixed shared suite.
The comparison covers complete configured agents with different generation
prompts and orchestration, so the difference is interpreted at the system level.

\section{Related Work}
\label{sec:related-work}

\paragraph{Diagnosis and cloud support systems.}
D-Bot, DBMind, Panda, and Andromeda support diagnosis using different
combinations of monitoring data, tools, documents, and historical cases
~\cite{zhou2024dbot,zhou2021dbmind,singh2024panda,chen2025andromeda}.
TickIt dynamically routes tickets by topic and correlates them to reduce
duplicate escalations~\cite{liu2025tickit}; our focus is the evidence,
admissible actions, and verified outcomes of the resulting support tasks.
RCAgent preserves observations behind snapshot keys~\cite{wang2024rcagent},
DBAIOps structures operational experience~\cite{zhou2026dbaiops}, and DBAgent
combines learned tool use with grounded reports, audits, human approval for risky
operations, and versioned approval of knowledge updates~\cite{chen2026dbagent}.
Our runtime maintains dependencies between lifecycle checks:
missing evidence triggers condition-linked
acquisition, changed plans or dependency versions invalidate affected decisions,
and authorized execution still requires an outcome predicate for closure.
These rules connect diagnostic support, controlled actions, and declarative
data-task compilation within one runtime.

\paragraph{AIOps and cloud RCA evaluation.}
RCAEval provides fault-injected telemetry datasets and a reproducible RCA
evaluation framework~\cite{pham2025rcaeval}. AIOpsLab provides interactive
cloud environments with fault injection, workload generation, and agent
evaluation~\cite{chen2025aiopslab}. Our evaluation complements these controlled
environments with a production cohort that separately measures diagnostic
acceptance and follow-up recovery. Frozen replays isolate localized feedback
and outcome checks, connecting mechanism-level controls to observed support
outcomes without equating an acceptable report with a resolved incident.

\paragraph{Agent validation.}
\(\tau\)-bench checks final states and required replies, with
\(\mathrm{pass}^k\) measuring success across all \(k\) runs~\cite{yao2025taubench};
Gritta et al.\ evaluate protocol compliance over agent
trajectories~\cite{gritta2026process}. We link these complementary checks in
runtime control: failed predicates trigger evidence acquisition, bounded
revision, or scoped review. Human approval permits an attempt; applicable
outcome predicates determine closure.

\paragraph{Constrained and declarative data systems.}
DIN-SQL decomposes text-to-SQL into prompted subtasks~\cite{pourreza2023dinsql};
LitE-SQL combines schema retrieval, fine-tuning, and execution
feedback~\cite{piao2026litesql}; TriSQL
combines schema selection, structure-aware generation, and complexity-aware
refinement~\cite{su2026trisql}. These methods report accuracy gains on evaluated
benchmarks.
Pacta separates model-selected computation from deterministic lowering under
trusted declarations. PICARD constrains decoding through incremental
parsing with schema and scope checks~\cite{scholak2021picard};
Pacta's compiler checks applicable metric
semantics, dimension exposure, and join grain, rejecting declared violations
before execution. Bounded catalog views constrain model references while
compiler-side dependency closure retains the information needed for lowering.
LOTUS provides per-operator statistical accuracy guarantees for selected
semantic operator optimizations relative to reference algorithms~\cite{patel2025lotus};
Palimpzest selects physical plans for declarative programs using sampled
estimates of quality, runtime, and
cost~\cite{liu2025palimpzest}. Pacta's declaration-based plan validity is distinct
from statistical operator quality or sampled plan-quality estimates; separate
result predicates establish query closure. Its guarantees depend on trusted
metadata, and workflow compilation establishes type and declaration
compatibility. Text-to-Big SQL emphasizes end-to-end latency, cost, and data
scale beyond accuracy~\cite{eizaguirre2026bigsql}; our evaluation reports
model-resource use alongside full-pipeline accuracy.

\section{Conclusion}
\label{sec:conclusion}

We present a big-data agent that connects evidence, plans, and verified outcomes
through contracts instantiated from versioned domain knowledge. Within this
shared lifecycle, localized feedback guides correction and outcome predicates
determine closure; Pacta applies the same contract boundaries through
declaration-based validation and deterministic compilation. Controlled studies
provide evidence for this design through fewer false completions, better
cause-and-action judgments, and improved query correctness on the development
cohort. Production follow-up confirms recovery in outcome-evaluable runs, while
complete-agent comparisons show higher operational outcome-pass rates and
data-task accuracy on shared suites, with the strongest operational separation
in safeguard handling. Together, these findings support preserving the
dependencies between evidence, authorized plans, and task outcomes: diagnoses
remain grounded in identifiable sources, writes remain bound to approved
arguments, and queries require trusted declarations and result coverage.

\bibliographystyle{unsrtnat}
\bibliography{references}

\end{document}